\pdfoutput=1
\RequirePackage[T1]{fontenc}
\documentclass[letterpaper,twoside,journal]{IEEEtran}

\usepackage{kotex}
\usepackage{etoolbox}
\makeatletter
\patchcmd{\Gread@pdf}{\Gread@transgrouptrue}{\Gread@transgroupfalse}{}{}
\makeatother
\usepackage{graphicx,amssymb,amsmath,cases,cite,booktabs,balance,acro,braket,bbm,array,multirow,makecell,xcolor,rotating,microtype,url}
\usepackage{tikz}
\usetikzlibrary{arrows.meta,positioning,calc}
\usepackage[hidelinks]{hyperref}

\hypersetup{
	pdftitle={Quantum-Reservoir Rydberg Atomic Receivers With Agentic Intelligence},
	pdfauthor={Abrar Ul Haque, Uman Khalid, Trung Q. Duong, Kaibin Huang, and Hyundong Shin}
}

\newcommand{\B}[1]{\mathbf{#1}}
\newcommand{\M}[1]{\boldsymbol{#1}}
\newcommand{\R}{\mathbbmss{R}}
\newcommand{\lra}[1]{\ensuremath{(#1)}}
\newcommand{\lrA}[1]{\ensuremath{\left(#1\right)}}
\newcommand{\lrB}[1]{\ensuremath{\left[#1\right]}}
\newcommand{\lrC}[1]{\ensuremath{\left\{#1\right\}}}

\DeclareAcronym{AI}{
	short = {AI},
	long = {artificial intelligence}
}
\DeclareAcronym{BER}{
	short = {BER},
	long = {bit error rate}
}
\DeclareAcronym{DSP}{
	short = {DSP},
	long = {digital signal processing}
}
\DeclareAcronym{DT}{
	short = {DT},
	long = {digital twin}
}
\DeclareAcronym{EIT}{
	short = {EIT},
	long = {electromagnetically induced transparency}
}
\DeclareAcronym{EVM}{
	short = {EVM},
	long = {error vector magnitude}
}
\DeclareAcronym{ISAC}{
	short = {ISAC},
	long = {integrated sensing and communication}
}
\DeclareAcronym{LLM}{
	short = {LLM},
	long = {large language model}
}
\DeclareAcronym{LO}{
	short = {LO},
	short-plural = {s},
	long = {local-oscillator},
	long-plural = {s}
}
\DeclareAcronym{QAM}{
	short = {QAM},
	long = {quadrature amplitude modulation}
}
\DeclareAcronym{RAR}{
	short = {RAR},
	short-plural = {s},
	long = {Rydberg atomic receiver},
	long-plural = {s}
}
\DeclareAcronym{RF}{
	short = {RF},
	long = {radio frequency}
}
\DeclareAcronym{RRA}{
	short = {RRA},
	short-plural = {s},
	long = {Rydberg-reservoir agent},
	long-plural = {s}
}
\DeclareAcronym{SNR}{
	short = {SNR},
	long = {signal-to-noise ratio}
}
\DeclareAcronym{VQC}{
	short = {VQC},
	long = {variational quantum circuit}
}

\begin{document}
	
	\title{
		Quantum-Reservoir Rydberg Atomic Receivers\\ With Agentic Intelligence 
	}		
	\author{
		Abrar~Ul~Haque, 
		Uman~Khalid,
		Trung~Q.~Duong,~\IEEEmembership{Fellow,~IEEE},
		Kaibin Huang,~\IEEEmembership{Fellow,~IEEE},
		and
		Hyundong~Shin~(신현동),~\IEEEmembership{Fellow,~IEEE}
		\thanks{
			A.~Ul~Haque, 
			U.~Khalid,
			and H.~Shin 
			are with the Department of Electronics and Information Convergence Engineering,
			Kyung Hee University,
			1732 Deogyeong-daero, Giheung-gu,
			Yongin-si, Gyeonggi-do 17104 Korea
			(e-mail: hshin@khu.ac.kr). 
			T.~Q.~Duong is with 
			the Faculty of Engineering and Applied Science, Memorial University of Newfoundland, St. John's, NL A1C 5S7, Canada, 
			and is also with the School of Electronics, Electrical Engineering and Computer Science, Queen's University Belfast, Belfast, U.K.
			(e-mail: tduong@mun.ca). 
			K.~Huang is with 
			the Department of Electrical and Electronic Engineering, 
			The University of Hong Kong, 
			Hong Kong SAR, China 
			(e-mail: huangkb@eee.hku.hk).
		}
	}
	\markboth{
		Institute for Communications and Quantum Nexus $|$ Kyung Hee University}{
		Ul~Haque \textit{\MakeLowercase{et al.}}:
		Quantum-Reservoir Rydberg Atomic Receivers With Agentic Intelligence
	}

	\maketitle  

	\begin{abstract}
		\textls[-1]{\acp{RAR} offer a quantum-optical approach to \ac{RF} sensing and reception by mapping incident electromagnetic fields onto the optical response of highly excited atomic states. Recent demonstrations show promise for calibrated field measurement, spectrum awareness, and communication-oriented reception. However, practical \ac{RAR} operation remains challenging, as receiver performance depends on tightly coupled \ac{RF}, optical, atomic, and environmental conditions. Signal degradation can arise from wireless-channel variation, optical drift, atomic-state mismatch, calibration aging, or receiver-side instability, making manual or fixed control insufficient. This article proposes an agentic \ac{AI} framework for autonomous \ac{RAR} operation that treats the receiver as an adaptive quantum-enabled cyber-physical system with perception, memory, reasoning, action, and feedback capabilities. A central contribution is the integration of a \ac{RRA}, which uses neutral-atom Hamiltonian dynamics as a nonlinear reservoir-computing substrate to map receiver-state telemetry into bounded decisions for calibration, diagnosis, operating-point selection, and control across multiple time scales. A simulated receiver-state-aware calibration case study illustrates how \ac{RRA} control adapts calibration actions to channel- and receiver-side impairments while balancing accuracy, calibration overhead, and receiver availability. These results motivate agentic \ac{AI} with Rydberg reservoir computing as a promising control paradigm for autonomous, receiver-state-aware \acp{RAR} capable of maintaining reliable \ac{RF} sensing and reception under dynamic environmental, hardware, and wireless conditions.}
	\end{abstract}

	\acresetall
	
	\section{Introduction}
	\label{sec:1}
	
	\IEEEPARstart{R}{ydberg} 
	atomic receivers (\acsp{RAR}) have emerged as a quantum-optical alternative to conventional \ac{RF} front ends, mapping incident electromagnetic fields onto the optical response of highly excited atomic states rather than relying on metallic antennas and electronic down-conversion~\cite{CZH:26:IEEE_M_COM}. This atom-based reception mechanism offers calibrated field measurement, frequency tunability, and operation in electromagnetically complex environments, making it particularly relevant as future wireless networks evolve from connectivity-centric systems into intelligent platforms that communicate, sense, localize, monitor spectrum usage, and adapt with limited human intervention~\cite{GCY:25:IEEE_M_WC}.

		\textls[-2]{However, these advantages do not automatically make \acp{RAR} practical communication receivers, since their operation depends on tightly coupled \ac{RF}, optical, atomic, and environmental parameters.
	Practical \ac{RAR} operation is therefore a dynamic receiver-management problem.
	A degradation in received signal quality can originate from wireless channel variation, external interference, optical drift, atomic-state mismatch, calibration aging, receiver-state variation, or their combination. Since similar symptoms may require different responses---for example, pilot updates for channel-induced phase rotation and recalibration for receiver-side drift---treating all degradation as a channel or \ac{DSP} problem is insufficient. A practical \ac{RAR} needs to diagnose the cause, select receiver actions, and adapt while balancing accuracy, latency, and availability.}

	This receiver-management challenge motivates agentic \ac{AI} for autonomous \ac{RAR} control. Here, \emph{agentic} denotes an explicit organization of perception, memory, bounded action selection, and feedback around a receiver-level objective. Conventional adaptive receivers already employ feedback and intelligent control; the contribution is the coordination of these functions around \ac{RAR}-specific optical, atomic, \ac{RF}, and calibration state. Unlike an isolated field estimator or drift classifier, the controller selects corrective actions and evaluates their consequences. Existing \ac{RAR} studies provide the sensing and reception foundation, while this work focuses on receiver-state-aware management. A Rydberg reservoir supplies one candidate decision engine; the architecture also admits classical controllers.
	This article makes the following contributions.
	\begin{itemize}
		\item We formulate \ac{RAR} operation as a cross-layer autonomy problem across \ac{RF}, optical, atomic, calibration, and digital layers, showing that receiver-side drift and wireless-channel variation produce similar degradation yet require different corrective actions.

		\item We propose an agentic \ac{AI} architecture for autonomous \ac{RAR} operation that integrates perception, memory, reasoning, action, and feedback, enabling the receiver to estimate its state, diagnose degradation, select bounded corrective actions, and evaluate their impact across multiple time scales.
		
		\item We present a simulated receiver-state-aware calibration case study on a \ac{QAM} \ac{RAR} uplink subject to channel- and receiver-side impairments, comparing a \ac{RRA} with startup-only calibration, periodic recalibration, reactive \ac{BER}-triggered recalibration, and a classical reservoir controller.
		
		\item We discuss open research challenges for practical agentic \acp{RAR}, including safe control, physics-informed \acp{DT}, sim-to-real transfer, reproducible benchmarks, hybrid integration with classical receivers, and network-assisted operation.
	\end{itemize}

	\section{Rydberg Atomic Receivers} 
	\label{sec:2}

	\subsection{Operating Principles}
	\label{subsec:rar_principles}
	
	\acp{RAR} are quantum \ac{RF} front ends that use highly excited atomic states as field-sensitive transducers. In a typical vapor-cell implementation, a probe laser couples a ground state to an excited state, while a coupling laser connects it to a Rydberg state. Quantum interference suppresses probe absorption, creating an \ac{EIT} window. A near-resonant \ac{RF} field couples neighboring Rydberg states and can split this feature into an Autler--Townes doublet. In the resolved resonant regime, the splitting is proportional to the field amplitude through the transition dipole moment~\cite{SPB:24:NAT_REV_PHYS}. For phase-sensitive reception, a signal and an \ac{RF} \ac{LO} mix in the atomic medium, producing an optical beat for photodetection and classical processing. The supplemental material~\cite[Fig.~\ref{fig:S1}]{CQILAB:QRARsupplemental} illustrates the energy levels and qualitative transmission spectra.
This operating principle gives \acp{RAR} several distinctive features that are attractive for wireless sensing and communication. Their frequency response is tuned by selecting different atomic transitions, their optical readout enables \ac{RF} measurement without a fully metallic front end at the sensing point, and their response is directly linked to atomic properties for calibrated electric-field measurement and \ac{RF} metrology~\cite{ZSY:26:NPJ_QM}. These characteristics make \acp{RAR} particularly relevant for applications in which field calibration, spectrum awareness, tunability, or operation in electromagnetically complex environments is important~\cite{TLW:24:SCI_ADV}.

	\subsection{Wireless Maturity}
	\label{subsec:rar_progress}
	
	Beyond basic electric-field sensing, \acp{RAR} have been explored as receivers for communication-oriented waveforms. Rydberg systems have been used to receive amplitude-, frequency-, phase-, and digitally modulated signals, and several studies have explored microwave and millimeter-wave operation relevant to emerging wireless bands~\cite{ASR:20:IEEE_M_AES, BMW:25:NAT_COM}. These results indicate that \acp{RAR} can support selected functions in future wireless systems, including calibrated \ac{RF} monitoring, spectrum sensing, interference characterization, channel awareness, and resilient reception in specialized scenarios.	
	Nonetheless, the current maturity of \ac{RAR} technology warrants careful assessment. Most communication demonstrations remain laboratory-scale proof-of-concept systems. Practical deployment still faces limitations in sensitivity-bandwidth tradeoffs, dynamic range, laser stabilization, vapor-cell packaging, calibration repeatability, and integration with standard wireless protocols. For this reason, the most realistic near-term path is to deploy them as specialized quantum-enhanced front ends that complement classical receivers in tasks where their unique sensing and calibration capabilities are valuable.
	
	\subsection{Control Challenges}
	\label{subsec:rar_control_needs}
	
	The practical challenge is that an \ac{RAR} is not a static receiver. Its performance depends on several coupled variables across atomic, optical, \ac{RF}, and digital domains. The selected Rydberg transition determines the \ac{RF} band of interest. Laser detuning and optical power shape the transparency spectrum and readout contrast. Vapor-cell temperature governs atomic density and optical depth. Background electric or magnetic fields bias the spectral response. Mechanical drift and optical misalignment degrade signal quality. These factors interact with ordinary wireless effects such as fading, interference, waveform dynamics, and changing propagation conditions.
		As a result, the receiver needs to continuously interpret whether performance changes originate from the external \ac{RF} environment or from the receiver itself. 
	This ambiguity creates a receiver-control problem: the system needs to decide when recalibration is needed, whether degradation reflects signal variation or receiver drift, and whether to adjust detuning, run a calibration sweep, change the monitored band, or continue reception.

\begin{sidewaysfigure*}
		\centering
		\includegraphics[
		width=\textheight,
		height=\textwidth,
		keepaspectratio
		]{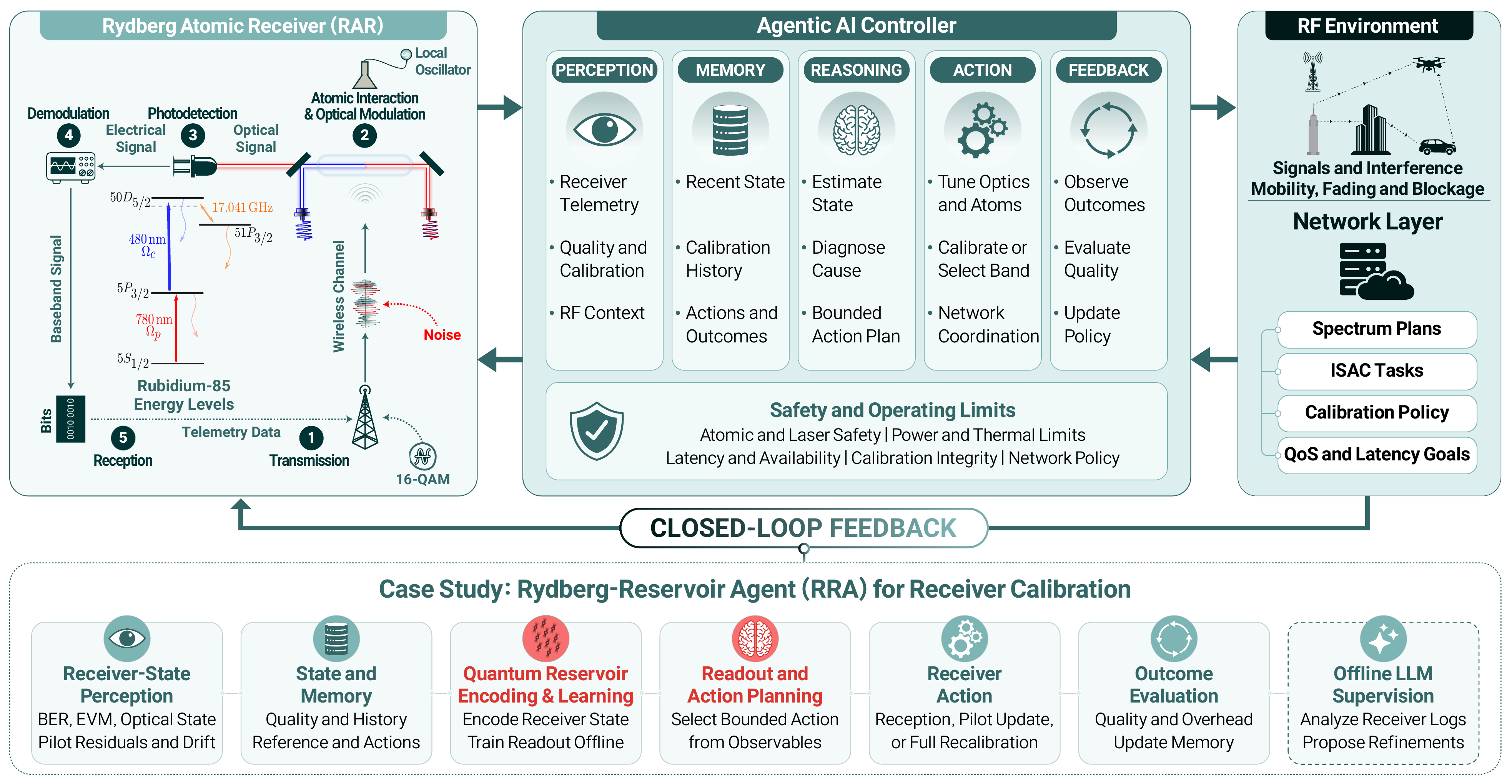}
		\caption{Agentic artificial intelligence (AI) architecture for a Rydberg atomic receiver (RAR). The RAR converts radio-frequency (RF) signals to optical readout; a distinct Rydberg-reservoir agent (RRA) selects bounded receiver actions. Receiver telemetry enters the controller, bounded commands return to the receiver, and the controller exchanges reports, context, and policies with the network. The lower workflow links receiver-state observations and memory to reservoir encoding, action selection, receiver control, and performance feedback, with action outcomes updating memory; logs support offline large language model (LLM) supervision. Quantum-reservoir encoding and readout inference operate online; readout training and validation of proposed refinements occur offline. Outcomes update memory. Network assistance is proposed but is not evaluated in the local calibration study. BER: bit error rate; EVM: error vector magnitude; ISAC: integrated sensing and communication; QAM: quadrature amplitude modulation; QoS: quality of service.}
		\label{fig:Fig2}
	\end{sidewaysfigure*}

	Conventional machine learning can support parts of this process: a classifier identifies a modulation format, a regressor estimates field strength, and an anomaly detector flags abnormal receiver behavior. However, these task-specific models do not by themselves provide receiver-level autonomy. \ac{RAR} operation requires a higher-level controller that combines observations, diagnoses likely causes, selects actions, evaluates outcomes, and updates its behavior over time.
	This requirement motivates the next section's agentic perspective: an \ac{RAR} is an adaptive receiver whose operations are managed across multiple time scales. Fast loops handle optical readout, filtering, field estimation, and demodulation. Slower loops handle drift detection, calibration scheduling, transition selection, and coordination with network intelligence. Agentic \ac{AI} provides the organizing principle that ties these functions into a closed-loop receiver-control architecture. The supplemental material~\cite[Fig.~\ref{fig:S2}]{CQILAB:QRARsupplemental} presents the overall quantum-reservoir \ac{RAR} architecture, integrating the Rydberg \ac{RF} front end, the perception-to-action pipeline, and \ac{LLM}-based orchestration into a receiver-state-aware design. Fig.~\ref{fig:Fig2} summarizes this closed-loop architecture, showing how the \ac{RAR}, the \ac{RF} environment, and the agentic controller interact through perception, memory, reasoning, action, and feedback.

	\section{Agentic Rydberg Atomic Receivers: Architecture and Design Principles}
	\label{sec:3}

	This section presents the agentic \ac{AI} architecture for autonomous \ac{RAR} operation, organized around five functional layers, a multiple-time-scale control hierarchy, local and network-assisted operating modes, and a set of design principles. Receiver-level autonomy requires a control layer that interprets receiver conditions, selects bounded actions, and verifies their impact. We refer to this layer as an agentic \ac{RAR} controller, whose intermediate decision engine is implemented as an \emph{\ac{RRA}}. The \ac{RAR} performs \ac{RF}-to-optical transduction through atom-field interaction, whereas the \ac{RRA} uses neutral-atom Hamiltonian dynamics as a quantum computational substrate for receiver-management decisions. The reservoir agent therefore operates above the sensing mechanism, coordinating \ac{RF}, optical, atomic, and digital functions toward communication or sensing objectives, as illustrated in~\cite[Fig.~\ref{fig:S2}]{CQILAB:QRARsupplemental}.
	The supplemental material~\cite[Table~\ref{tab:S1}]{CQILAB:QRARsupplemental} compares conventional \acs{RF} receivers, passive Rydberg sensors, and the agentic Rydberg receiver, contrasting sensing, processing, and receiver-management roles; conventional receivers can also employ adaptive control.

	\subsection{From Task-Specific Learning to Receiver-Level Autonomy}
	
	Most \ac{AI} methods in wireless systems are task-specific: they classify modulation, estimate channels, detect spectrum occupancy, predict blockage, or select beams within predefined pipelines. Such models are useful, but their inputs, outputs, and objectives are typically fixed. \ac{RAR} operation requires broader receiver-level autonomy. 
	These receiver decisions are coupled: calibration improves long-term field accuracy but interrupts reception, while a highly sensitive operating point improves weak-signal detection but reduces robustness under environmental drift~\cite{CZH:25:IEEE_J_JSAC,CZC:26:IEEE_J_TWC}.
		Agentic control addresses this coupling by managing action sequences instead of isolated inferences. A task-specific model estimates field strength or detects drift; an agentic controller decides when to invoke that model, how to interpret its output, and which receiver action follows. In this architecture, the decision process is realized through an \ac{RRA}, which encodes receiver-state telemetry into neutral-atom Hamiltonian dynamics, allowing Rydberg interactions to form a nonlinear reservoir state from which bounded receiver-management actions are selected. This distinction is important, as a practical \ac{RAR} combines specialized models, physical constraints, calibration routines, and control policies---not a single end-to-end neural network.

	\subsection{Functional Architecture}
	
	The agentic architecture consists of five connected functions: perception, memory, Rydberg-reservoir reasoning and planning, action, and feedback. These functions can be realized using physics-based models, statistical inference, optimization, reinforcement learning, \acp{DT}, \ac{LLM}-based orchestration, \aclp{VQC} or neutral-atom Hamiltonian dynamics.

	\subsubsection{Perception}
	
	The perception layer converts raw measurements into a structured receiver state containing both wireless information and receiver-health information. Observations include optical transmission spectra, \ac{EIT} peak position, Autler--Townes splitting, linewidth, optical contrast, laser detuning, optical power, vapor-cell temperature, received field strength, \ac{SNR}, demodulation quality, calibration residuals, and spectrum occupancy. The key objective is to separate external \ac{RF} effects from receiver-side effects. A decrease in signal quality can originate from fading or interference, but also from laser drift, temperature variation, optical misalignment, or degraded calibration. Kalman filters, particle filters, Bayesian networks, or learned encoders provide mechanisms for fusing these heterogeneous observations into a compact state representation with confidence information.
	
	\subsubsection{Memory}
	
	The memory layer stores information needed for temporal reasoning. Short-term memory holds recent spectra, signal-quality indicators, control actions, and calibration residuals; episodic memory records prior drift events, recovery actions, and recovery times; and long-term memory stores validated operating regions, transition-specific calibration curves, environmental sensitivity maps, and hardware-aging trends. This temporal structure is important since \ac{RAR} behavior is history-dependent: the same optical response admits different interpretations depending on the previous laser setting, calibration sequence, or temperature trajectory. The case study uses calibration references, pilot correction, recent quality windows, and action history; richer episodic and long-term retrieval remain architectural extensions.
	
	\subsubsection{Rydberg-Reservoir Reasoning and Planning}
	\label{sec:3:B:3}
	
	The reasoning layer selects actions based on receiver states, operational goals, hardware constraints, and past experience. Interacting Rydberg dynamics supply an input-dependent nonlinear feature map through local and pairwise observables~\cite{ANGY:22:PRXQ}. Classical reservoirs also combine fixed dynamics with trained readouts~\cite{JH:04:SCIENCE}, while compact neural controllers can map the same telemetry directly to actions. Readout-only training is therefore a shared advantage, not evidence of lower total computation. Physical compatibility concerns controllable atomic operations and a classical telemetry interface: the vapor-cell sensing medium and the interacting reservoir processor are distinct. Interpretability comes primarily from named receiver features and bounded actions; an individual reservoir coordinate is not a unique impairment diagnosis.
	In our simulated implementation, the intermediate reasoning layer is instantiated as an \ac{RRA}. At each decision instant, the agent observes an 11-dimensional receiver-state vector containing recent \ac{BER}, \ac{EVM}, probe-level shift, probe-contrast shift, readout variance, pilot-gain magnitude and phase, \ac{BER} and \ac{EVM} trends, time since last recalibration, and calibrated-reference separability. This vector is encoded through local detuning modulation of an 18-atom neutral-atom Hamiltonian system with van der Waals Rydberg interactions. The Rydberg dynamics are sampled over six readout steps, yielding single-atom Pauli-$\M{Z}$ observables and sampled pairwise $\M{Z}\M{Z}$ correlations for a 653-coordinate classical feature representation; Section~\ref{sec:4:C} specifies the evaluated construction. A lightweight trained readout then selects one of three bounded actions: continued reception, pilot update, or full recalibration.

	The Rydberg reservoir acts as the intermediate decision substrate, while its architecture and hyperparameters are coordinated by the slower supervisory layer. During a policy episode, the Hamiltonian parameters, detuning map, readout schedule, and selected $\M{Z}$/$\M{Z}\M{Z}$ observables remain fixed, providing a stable representation for bounded action selection. The \ac{LLM} supervisor inspects logs and proposes feature, cost, or reservoir refinements for offline validation before a later policy update, without issuing per-window actions. No isolated performance gain is attributed to \ac{LLM} supervision. Fast or safety-critical control loops need to remain under validated controllers with explicit physical limits.

	\subsubsection{Action}
	
	The action layer interfaces with controllable \ac{RAR} elements and the surrounding wireless system. \ac{RAR}-side actions include adjusting laser detuning, changing optical power, selecting an atomic transition, modifying readout settings, updating estimation filters, scheduling calibration, selecting measurement bandwidth, and switching between reception and calibration. Wireless-side actions include requesting reference signals, changing the monitored band, coordinating with an edge controller, and adapting waveform parameters. The action space is constrained by laser tuning ranges, optical power limits, temperature bounds, calibration duration, and acceptable service interruption. The objective is safe adaptation within validated operating regions---not unrestricted exploration.	
	For receiver-state-aware calibration, the \ac{RRA} uses a deliberately bounded set of actions: continued reception, pilot-based gain or phase correction, and full recalibration. Pilot updates address channel-like gain or phase distortion with low overhead, full recalibration restores the atomic reference when receiver drift invalidates the calibrated constellation, and continued reception avoids unnecessary intervention during stable or noise-dominated operation.
	
	\subsubsection{Feedback}
	
	The feedback layer evaluates whether an action improves receiver performance. Relevant signals include field-estimation error, demodulation quality, optical contrast, calibration residuals, receiver uptime, spectrum-detection confidence, recovery time, and network-level utility. Since feedback is typically multi-objective, the controller weighs performance gains against operational costs: calibration improves accuracy while reducing availability, and spectrum monitoring increases coverage while reducing dwell time on a critical band. 
	
	\subsection{Multi-Time-Scale Control}
	
	A practical agentic \ac{RAR} cannot rely on a single controller operating at one time scale. Wireless reception, optical stabilization, calibration, and long-term learning span different latency requirements. The architecture therefore separates fast receiver operation, intermediate adaptation, and slow supervisory learning, as shown in~\cite[Fig.~\ref{fig:S3}]{CQILAB:QRARsupplemental}. These scheduling levels express control requirements; achievable timing depends on acquisition, processing, and actuation latency.

	\subsubsection{Fast Receiver Operation}
		
		Fast loops operate at the physical and signal-processing layers, including photodetector readout, filtering, field estimation, demodulation, local stabilization, and other low-latency functions. These loops require deterministic timing and use conventional control, \ac{DSP}, or lightweight learned estimators. They follow the sample/symbol clock and pass timestamped quality and health summaries to intermediate adaptation, independently of \ac{LLM} inference.
		
		\subsubsection{Intermediate Adaptation}
		
		Intermediate loops operate on multiple-symbol telemetry windows; illustrative millisecond-to-second intervals depend on symbol rate and drift and handle drift detection, calibration scheduling, operating-point adjustment, receiver-health monitoring, and spectrum-observation decisions. In this architecture, the \ac{RRA} belongs to the intermediate loop, reasoning over accumulated receiver-state evidence and selecting physically meaningful calibration actions without directly replacing the fast optical-readout or demodulation loops. Actions are applied at permitted window boundaries, each followed by a new observation window.

	\subsubsection{Slow Supervisory Learning}
		
		Slow loops operate over minutes, hours, or experimental campaigns. They support diagnostic reasoning, Rydberg-reservoir policy refinement, \ac{DT} updates, experiment planning, human-readable reporting, and coordination with network-level intelligence. Logs and failure cases flow upward to offline supervision; proposed settings return through validation before a policy update, rather than directly changing fast-loop parameters.

		\subsection{Local and Network-Assisted Operation}
		
		The agentic \ac{RAR} controller supports local operation and a proposed network-assisted extension.
		
		\subsubsection{Local Mode}
		
		The agent stabilizes receiver operation, maintains calibration, and improves measurement reliability. This mode is the most realistic near-term configuration, as it requires minimal integration with cellular infrastructure. In local mode, the \ac{RRA} uses receiver-side telemetry and local pilot observations to select calibration actions without relying on network assistance.
		
		\subsubsection{Network-Assisted Mode}
		
		\textls[-1]{In the proposed network-assisted mode, the \ac{RAR} exchanges information with base stations, edge controllers, or network \acp{DT}~\cite{PGS:26:IEEE_M_WC}. The network provides reference signals, spectrum maps, localization priors, or interference reports; in return, the \ac{RAR} provides calibrated field measurements, spectrum observations, sensing outputs, and receiver-health indicators. This bidirectional exchange enables spectrum monitoring, interference diagnosis, \ac{RF} metrology, resilient reception, sensing-assisted communication, and \ac{ISAC}, while requiring the receiver to adapt as both hardware state and wireless environment change. In this mode, the \ac{RRA} uses network context to improve calibration timing and distinguish channel-side effects from receiver-side degradation. Network assistance is not evaluated in the present local calibration study.}
		
		\subsection{Design Principles}
		Five design principles guide the development of practical agentic \acp{RAR}, as summarized in~\cite[Table~\ref{tab:S1}]{CQILAB:QRARsupplemental}, which also consolidates open challenges and research directions for the agentic \ac{RAR}. Deployment requires including data acquisition in the control budget: \ac{BER} requires known reference bits or a validated decoder-assisted estimate, while optical indicators and pilots require synchronized measurements. Laser instability, atomic noise, finite coherence, and actuator settling constrain operation. Sim-to-real transfer requires experimentally calibrated models and testing across operating conditions, with bounded actions and a validated fallback. The supplemental material \cite[Section~\ref{sec:controller-scope}]{CQILAB:QRARsupplemental} specifies the evaluated controller and an analytical sensing-to-actuation timing budget.

\section{Case Study: Quantum-Reservoir Agentic Calibration for Rydberg Atomic Receivers}
\label{sec:4}

	\subsection{Receiver Model, Impairments, and Actions}
	\label{sec:4:B}
	
	The \ac{RAR} is modeled as a four-level ladder system. A probe laser and coupling laser establish the optical readout path, while an \ac{RF}-\ac{LO} drives the Rydberg-Rydberg transition. The information-bearing 16-\acs{QAM} signal is applied as a weak \ac{RF} modulation around the \ac{RF}-\ac{LO}. Each transmitted symbol experiences the wireless channel and additive \ac{RF} noise. The resulting \ac{RF} waveform is transduced by the \ac{RAR} into an optical response and matched-filtered to obtain the estimated symbol~\cite{GSH:26:IEEE_J_TCOM}. Optical readout noise is applied after the atomic response, providing complementary evidence about channel-side and receiver-side degradation.
	For each data, pilot, and calibration symbol, the time-dependent \ac{RAR} response is solved using RydIQule~\cite{MMV:24:CPC}. A fresh atomic sensor is constructed for every solve, without small-signal approximation, steady-state shortcut, or cached response lookup. Full recalibration sends all 16 known \ac{QAM} symbols through the current receiver state and rebuilds the calibrated atomic reference constellation. Symbol detection uses the Euclidean nearest-neighbor rule against the active reference constellation.
	
	\textls[-1]{Channel impairments include phase rotation, \ac{RF} noise increase, and Rayleigh fading; receiver impairments cover probe detuning, transit broadening, \ac{RF}-\ac{LO} amplitude drift, optical readout noise, and mixed receiver drift. The supplemental material~\cite[Table~\ref{tab:S2}]{CQILAB:QRARsupplemental} summarizes the evaluated impairments, their observable signatures, expected agent responses, and the simulation setup. The \ac{RRA} is compared with startup-only calibration, periodic full recalibration every 100 symbols, periodic full recalibration every 50 symbols, \ac{BER}-triggered recalibration, and a classical reservoir controller. The learned comparator uses the same eleven telemetry inputs and three actions, with 107 classical units producing 653 features and 1,962 affine-readout parameters. One frozen comparator model is evaluated in all twenty runs per scenario; its reset dynamics and fitting procedure are specified in \cite[Section~\ref{sec:scenario-analysis}]{CQILAB:QRARsupplemental}. The fixed and reactive schedules provide additional calibration-cost references.}

	\subsection{Agentic Controller Architecture}
	\label{sec:4:C}
	
	The controller specializes the layered architecture of Section~\ref{sec:3} into calibration control. The fast loop performs optical readout, matched filtering, and symbol detection. The intermediate loop is implemented by the \ac{RRA}, which uses neutral-atom Hamiltonian dynamics to map receiver-state telemetry into a reservoir state and then selects continued reception, pilot-based gain/phase correction, or full 16-symbol recalibration. The \ac{LLM} supervisor supports offline experiment and log analysis; online actions are selected by the \ac{RRA} readout.
	
	The perception state uses the eleven communication and receiver observables listed in Section~\ref{sec:3:B:3}.
	These features expose whether degradation is more consistent with channel variation, receiver drift, readout noise, or calibration aging. Memory stores the active reference constellation, pilot correction, recent quality windows, receiver-state history, past actions, recalibration times, and post-action feedback.
	
\begin{figure*}[!t]
	\centering
	\includegraphics[width=0.88\textwidth]{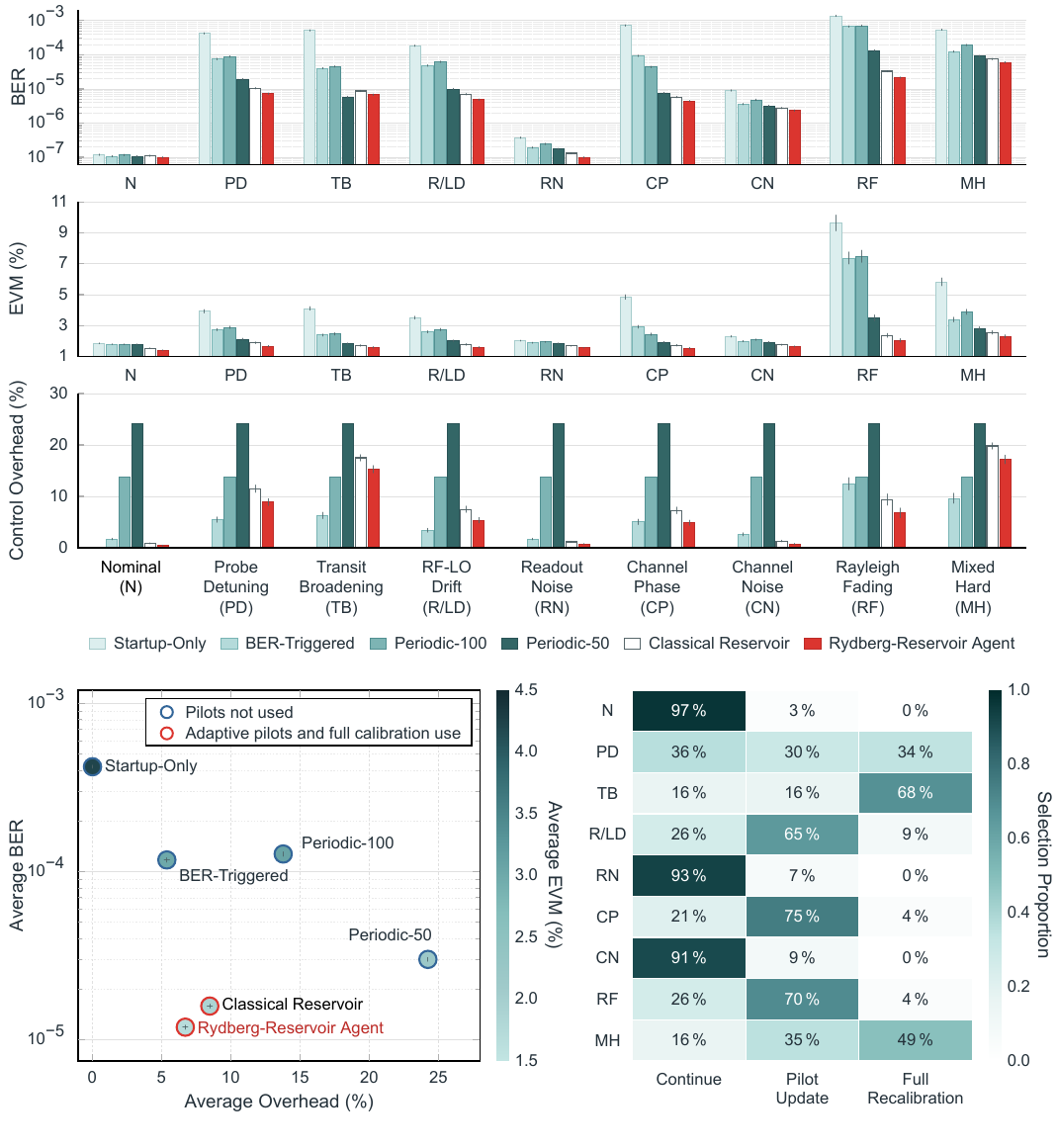}
	\caption{Calibration performance across nine impairment scenarios. Upper panels show BER, EVM, and control overhead; the lower-left panel shows equal-weight scenario means, with color indicating EVM. Whiskers indicate 95\% confidence intervals ($n=20$ independent runs per scenario and technique); each run stops at 100 observed bit errors. The lower-right panel shows RRA action proportions. Periodic overhead is the nominal cycle fraction. Control-symbol overhead excludes computational latency; interval construction is detailed in \cite[Section~\protect\ref{sec:evaluation-ci}]{CQILAB:QRARsupplemental}.}
	\label{fig:4}
\end{figure*}

	The \ac{RRA} weighs three interpretations of the current state: normal variation requiring no intervention, gain or phase distortion correctable by pilot update, and receiver drift that invalidates the calibrated atomic reference. 
	During \ac{DT} training, each candidate action is evaluated over the next receiver window using \ac{BER} recovery, \ac{EVM} reduction, and control overhead. The evaluated controller uses training-only normalization, trace-level train/validation/test separation, fixed reservoir dynamics, and a regularized affine readout. Its 653-coordinate vector concatenates the eleven inputs with eighteen $\M{Z}$ and eighty-nine $\M{Z}\M{Z}$ observables at each of six readout times. The inputs cover communication quality, receiver health, and temporal context; eighteen atoms provide an illustrative tractable reservoir rather than a demonstrated optimum. This configuration is used for the results in Fig.~\ref{fig:4}.

\subsection{Numerical Results and Analysis}

	The upper panels of Fig.~\ref{fig:4} show that the \ac{RRA} uses little control overhead under nominal operation and noise-dominated impairments, while increasing intervention under channel and receiver drift. The classical reservoir provides a learned comparison with the same available actions. Periodic schedules have fixed nominal overhead across scenarios, including noise events that recalibration cannot remove.
The lower-left panel illustrates the aggregate tradeoff. Startup-only calibration has the highest mean \ac{BER} and \ac{EVM}, with 0.0269\% mean overhead. Periodic-50 uses 24.24\% overhead; periodic-100 reduces this to 13.79\% with higher mean \ac{BER} and \ac{EVM}. \ac{BER}-triggered control uses a quality threshold without explicitly diagnosing the cause.
The lower-right panel shows continued reception in 91--97\% of decisions under nominal and noise-dominated conditions. Pilot updates account for 65--75\% under \ac{RF}-\ac{LO} drift, channel phase drift, and fading. Full recalibration accounts for 34\%, 68\%, and 49\% under probe detuning, transit broadening, and mixed impairments, respectively. These proportions describe action selection; overhead additionally depends on run lengths and control-symbol counts.

The \ac{RRA} has the lowest equal-weight mean \ac{BER} and \ac{EVM} among the six compared policies: $1.19\times10^{-5}$ and 1.70\%, with 6.73\% overhead. The classical reservoir yields $1.59\times10^{-5}$ \ac{BER}, 1.88\% \ac{EVM}, and 8.49\% overhead. Relative reductions are 25.10\%, 9.68\%, and 20.79\%, respectively, with lower reported values in all three metrics in each of the nine scenarios. These observations concern this comparator and evaluation, not universal quantum advantage.
Relative to periodic-50, mean overhead decreases by 72.25\%. \ac{EVM} and overhead improve in every scenario, while \ac{BER} improves in eight and increases under transit broadening from $5.82\times10^{-6}$ to $6.74\times10^{-6}$. Against \ac{BER}-triggered control, mean \ac{BER} and \ac{EVM} decrease by 89.86\% and 43.35\%, with 24.71\% higher overhead. The comparisons use equal-weight scenario means; confidence intervals quantify uncertainty within the specified evaluation, rather than treating the nine scenarios as repeated runs.

These results are interpreted within the scope of the case study. The 100-error stopping rule gives different observation lengths across policies and scenarios. The forward model is numerically solved within the four-level approximation but omits Doppler averaging, magnetic-sublevel structure, and finite laser linewidth. These effects can change quantitative performance and action rankings. The classical comparison controls the telemetry, action set, and fitted-readout budget; it does not isolate individual reservoir features or establish an optimal configuration. The interval calculations are conditional on the sampling assumptions stated in \cite[Section~\ref{sec:evaluation-ci}]{CQILAB:QRARsupplemental}.

\textls[-1]{For the evaluated controller, the affine readout requires 1,959 multiply-accumulates per decision and 1,962 stored parameters per decision. Reservoir evolution and measurement can dominate this small readout cost; an unrestricted eighteen-atom pure state alone contains $2^{18}$ complex amplitudes. Real-time calibration requires post-window decision and actuation delays to meet the receiver's control deadline; sensing-to-actuation latency also includes the telemetry-window duration. These analytical budgets do not establish measured latency or quantum speedup.}

\section{Conclusion}
\label{sec:5}

\acp{RAR} offer a quantum-optical route to \ac{RF} sensing and reception, supporting calibrated measurement, spectrum awareness, frequency tunability, and operation in electromagnetically complex environments. However, practical deployment requires treating \acp{RAR} not as passive quantum sensors, but as closed-loop receiver-control systems, since degradation may arise from channel or receiver-side effects. To address this need, we have developed an agentic \ac{AI} framework that coordinates receiver-state estimation, calibration, operating-point selection, drift diagnosis, and wireless objectives across multiple time scales. A central contribution is Rydberg reservoir computing for receiver-state-aware control. The \ac{RRA} uses neutral-atom Hamiltonian dynamics as a nonlinear reservoir-computing substrate, mapping receiver-state telemetry into bounded decisions for continued reception, pilot updating, and full recalibration. The simulated case study illustrates how receiver-state information supports different actions for channel and receiver degradation. The reported gains concern accuracy and control-symbol overhead relative to the compared calibration schedules and classical reservoir. The documented configuration makes the computational tradeoffs explicit; the comparisons establish performance within the evaluated scenarios and controller set.

\balance
\begingroup
\renewcommand{\IEEEbibitemsep}{0.27pt plus .5pt}

\endgroup

\clearpage
\nobalance
\pdfbookmark[0]{Supplemental Material}{supplemental}
\setcounter{section}{0}
\setcounter{subsection}{0}
\setcounter{subsubsection}{0}
\setcounter{figure}{0}
\setcounter{table}{0}
\setcounter{equation}{0}
\renewcommand{\thesection}{S-\Roman{section}}
\renewcommand{\thefigure}{S\arabic{figure}}
\renewcommand{\thetable}{S\arabic{table}}
\renewcommand{\theequation}{S\arabic{equation}}
\renewcommand{\theHsection}{S-\Roman{section}}
\renewcommand{\theHsubsection}{S-\Roman{section}-\Alph{subsection}}
\renewcommand{\theHfigure}{S\arabic{figure}}
\renewcommand{\theHtable}{S\arabic{table}}
\renewcommand{\theHequation}{S\arabic{equation}}
\acuseall

\twocolumn[{%
\begin{center}
	\vskip 0.75\baselineskip
	{\Huge $\M|$\,\emph{Supplemental Material}\hfill\null\\[0.3cm]
	Quantum-Reservoir Rydberg Atomic Receivers\\ With Agentic Intelligence\par}
	\vskip 1.5\baselineskip
	{\sublargesize Abrar~Ul~Haque, Uman~Khalid, Trung~Q.~Duong,~\IEEEmembership{Fellow,~IEEE}, Kaibin~Huang,~\IEEEmembership{Fellow,~IEEE}, and\\
	Hyundong~Shin~(신현동),~\IEEEmembership{Fellow,~IEEE}\par}
	\vskip 2.0em
\end{center}
}]

\section*{Acronyms}
	
	\begin{center}
	\begin{tabular}{ll}
			&\\
			ADC & \makecell[l]{Analog-to-Digital Converter} \\
			AI & \makecell[l]{Artificial Intelligence} \\
			API & \makecell[l]{Application Programming Interface} \\
			BER & \makecell[l]{Bit Error Rate} \\
			DSP & \makecell[l]{Digital Signal Processing} \\
			DT & \makecell[l]{Digital Twin} \\
			EVM & \makecell[l]{Error Vector Magnitude} \\
			I/Q & \makecell[l]{In-phase/Quadrature} \\
			LLM & \makecell[l]{Large Language Model} \\
			LO & \makecell[l]{Local-Oscillator} \\
			QAM & \makecell[l]{Quadrature Amplitude Modulation} \\
			RAR & \makecell[l]{Rydberg Atomic Receiver} \\
			RF & \makecell[l]{Radio-Frequency} \\
			RRA & \makecell[l]{Rydberg Reservoir Agent} \\
			SNR & \makecell[l]{Signal-to-Noise Ratio} \\
			16-QAM & \makecell[l]{16-ary Quadrature Amplitude Modulation} \\
			RF-LO & \makecell[l]{Radio-Frequency Local Oscillator} \\			\end{tabular}
	\end{center}

\begin{figure*}[!t]
\centering
\begin{tikzpicture}[
  x=1cm,y=1cm,
  >={Latex[length=1.8mm,width=1.25mm]},
  font=\fontsize{9}{11}\selectfont,
  every node/.style={inner sep=1.4pt},
  level/.style={draw=black,line width=.7pt},
  field/.style={<->,line width=1pt},
  axis/.style={->,draw=black,line width=.6pt},
  spectrum/.style={line width=1pt,smooth}
]
\definecolor{SthreeProbe}{RGB}{210,35,35}
\definecolor{SthreeCoupling}{RGB}{25,80,205}
\definecolor{SthreeSignal}{RGB}{0,135,60}
\path[use as bounding box] (0,0) rectangle (16,5.5);

\node[anchor=west,font=\fontsize{10}{12}\selectfont\bfseries]
  at (.25,5.14) {(a) Four-level ladder};
\foreach \yy/\state in {.85/g,1.95/e,3.35/r} {
  \draw[level] (.65,\yy)--(3.35,\yy);
  \node[anchor=west,text=black,font=\fontsize{10}{12}\selectfont]
    at (3.52,\yy) {$|\state\rangle$};
}
\draw[level] (.65,4.45)--(3.35,4.45);
\node[anchor=west,text=black,font=\fontsize{10}{12}\selectfont]
  at (3.52,4.45) {$|r^{\mbox{\fontsize{8}{8}\selectfont$\prime$}}\rangle$};
\draw[field,SthreeProbe] (1.45,.91)--(1.45,1.89);
\node[anchor=west,text=SthreeProbe] at (1.75,1.40) {Probe};
\draw[field,SthreeCoupling] (1.45,2.01)--(1.45,3.29);
\node[anchor=west,text=SthreeCoupling] at (1.75,2.65) {Coupling};
\draw[field,SthreeSignal] (1.45,3.41)--(1.45,4.39);
\node[anchor=west,text=SthreeSignal] at (1.75,3.90) {Signal (RF)};

\node[anchor=west,font=\fontsize{10}{12}\selectfont\bfseries]
  at (5.15,5.14) {(b) Probe transmission};
\draw[axis] (6.10,1.05)--(15.65,1.05);
\draw[axis] (6.10,1.05)--(6.10,4.65);
\node[rotate=90,text=black] at (5.55,2.75) {Transmission};
\node[anchor=north,text=black] at (10.70,.42) {Detuning};
\draw[black,line width=.5pt] (10.70,1.05)--(10.70,.92);
\node[anchor=north,text=black] at (10.70,.88) {0};

\draw[spectrum,SthreeProbe,domain=-4.25:4.25,samples=241]
  plot ({10.70+\x},{1.42+2.42*exp(-\x*\x/.40)});
\draw[spectrum,SthreeSignal,dash pattern=on 4pt off 2.2pt,
      domain=-4.25:4.25,samples=321]
  plot ({10.70+\x},{1.42+1.98*exp(-(\x-1.35)*(\x-1.35)/.28)
                           +1.98*exp(-(\x+1.35)*(\x+1.35)/.28)});

\draw[black,line width=.45pt,densely dotted] (9.35,3.53)--(9.35,4.15);
\draw[black,line width=.45pt,densely dotted] (12.05,3.53)--(12.05,4.15);
\draw[<->,black,line width=.6pt] (9.35,4.13)--(12.05,4.13);
\node[anchor=south,text=black] at (10.70,4.25) {AT splitting};

\draw[spectrum,SthreeProbe] (13.05,4.45)--(13.55,4.45);
\node[anchor=west,text=black] at (13.70,4.45) {Signal off (EIT)};
\draw[spectrum,SthreeSignal,dash pattern=on 4pt off 2.2pt]
  (13.05,4.00)--(13.55,4.00);
\node[anchor=west,text=black] at (13.70,4.00) {Signal on (AT)};
\end{tikzpicture}
\caption{RAR transduction. (a) The probe (red) and coupling (blue) fields address a ground state $|g\rangle$, an excited state $|e\rangle$, and a Rydberg state $|r\rangle$; the signal RF field (green) couples $|r\rangle$ to a neighboring Rydberg state $|r'\rangle$. (b) With the RF field off, electromagnetically induced transparency (EIT) produces a narrow transmission feature. A sufficiently strong near-resonant RF field creates a resolved Autler--Townes (AT) doublet. The splitting is proportional to the RF field amplitude through the transition dipole moment in the resolved resonant regime. Curves and spacings are qualitative; finite linewidth and detuning affect the observed response.}
\label{fig:S1}
\end{figure*}
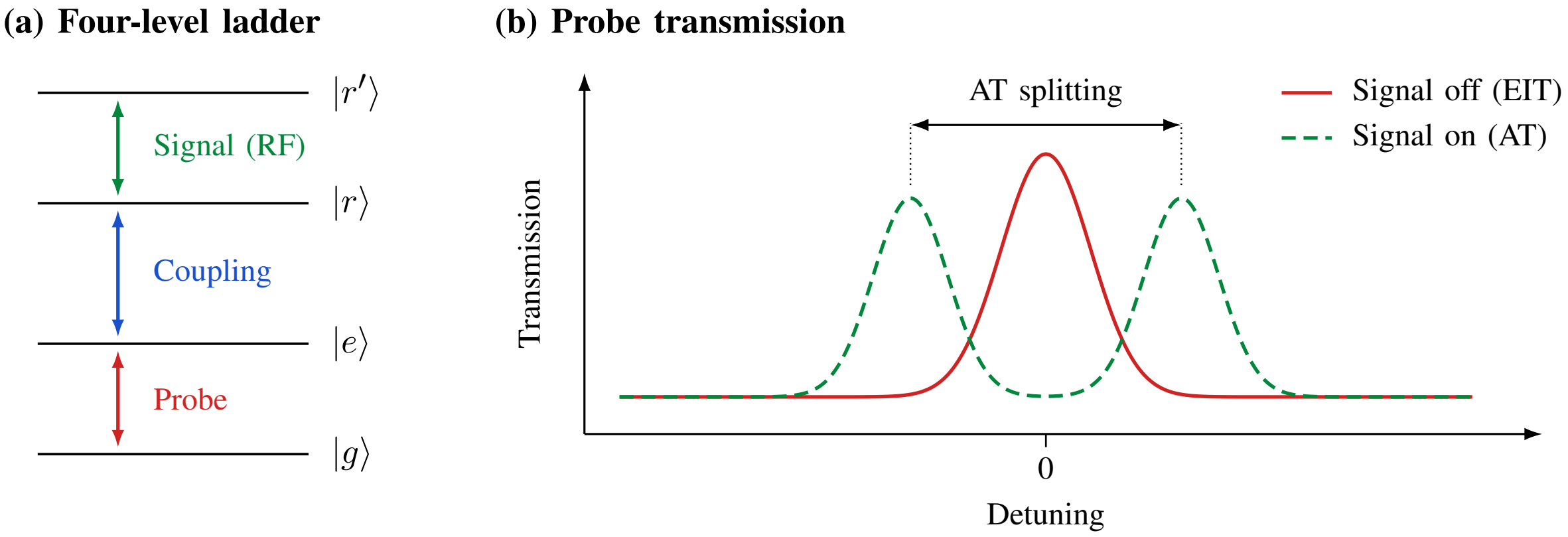

	\begin{sidewaysfigure*}
		\centering
		\includegraphics[
		width=\textheight,
		height=\textwidth,
		keepaspectratio
		]{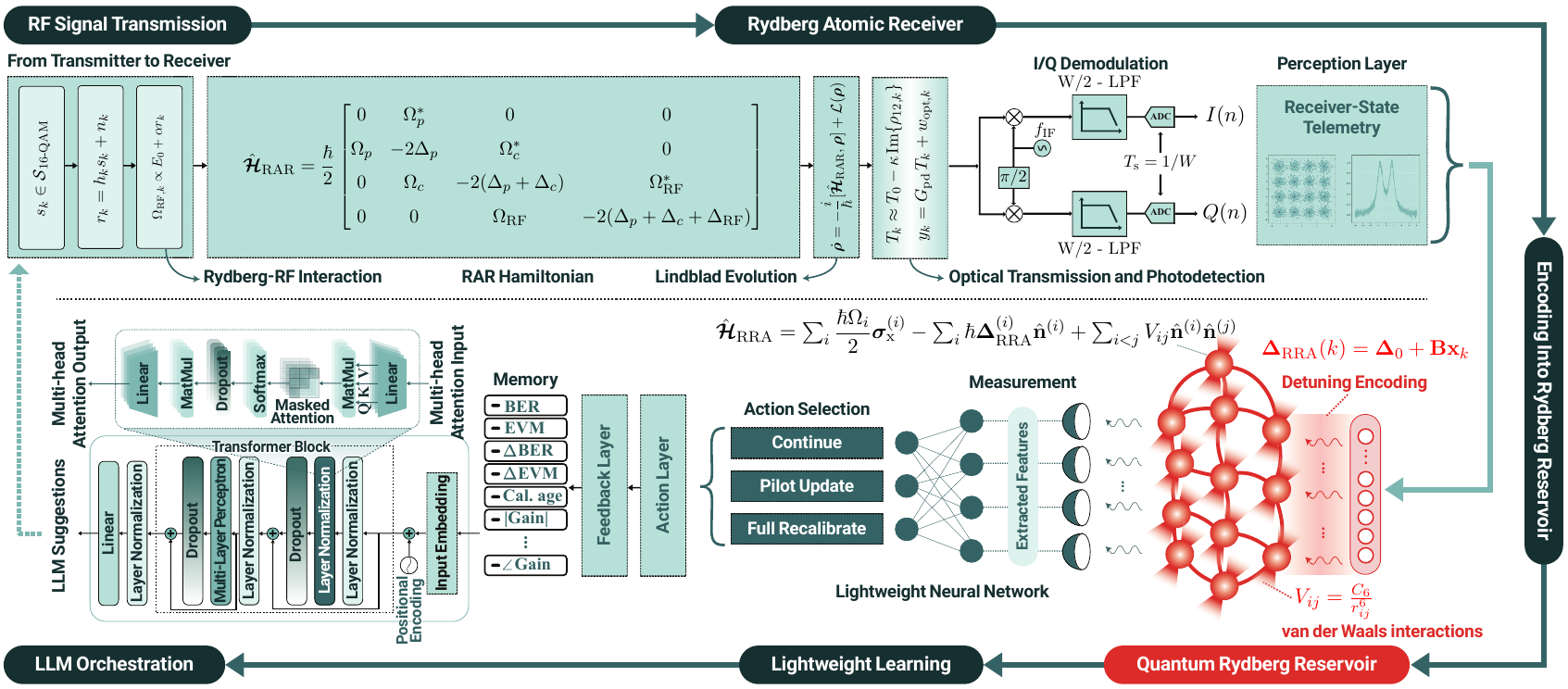}
		\caption{
			Quantum-reservoir RAR architecture with agentic intelligence. The transmitted 16-ary quadrature amplitude modulation (QAM) symbol $s_k \in \mathcal{S}_{16\text{-}\mathrm{QAM}}$ propagates through the RF channel and drives the \ac{RAR} front end through the RF Rabi frequency \(\Omega_{\mathrm{RF},k}\). The upper path shows RF signal transmission, Rydberg-\ac{RF} interaction, the four-level RAR Hamiltonian $\hat{\M{\mathcal{H}}}_{\mathrm{RAR}}$, Lindblad evolution, optical transmission, photodetection, and in-phase/quadrature (I/Q) demodulation. The analog-to-digital converter (ADC) outputs provide baseband observations \(I(n)\) and \(Q(n)\), together with receiver-state telemetry for the perception layer. This telemetry includes the BER, error vector magnitude (EVM), calibration age, pilot-gain magnitude and phase, and other optical/readout features that summarize signal quality, receiver drift, and calibration validity. The perception state is encoded into the RRA through detuning modulation, where the neutral-atom Hamiltonian $\hat{\M{\mathcal{H}}}_{\mathrm{RRA}}$ and van der Waals interactions generate nonlinear reservoir features. A trainable readout maps the extracted features to bounded receiver-management actions, including continued reception, pilot update, and full recalibration. The memory and feedback layers retain BER/EVM trends, calibration history, receiver-state evolution, and action outcomes, while the large language model (LLM) orchestration block provides supervisory suggestions for policy refinement. The receiver data path, bounded calibration-decision path, and offline supervisory-update path exchange classical information. The numerical evaluation concerns local calibration; broader orchestration and network functions remain architectural extensions.
		}
		\label{fig:S2}
	\end{sidewaysfigure*}

	\begin{table*}[t!]
		\centering
		\caption{
			Receiver architectures, design principles, open challenges, and research directions
		}
		\label{tab:S1}
		
\begin{tabular*}{\linewidth}{@{\extracolsep{\fill}}llll}
			\toprule
			
			\textbf{Dimension}
			& \makecell[l]{\textbf{Classical \ac{RF} Receiver}}
			& \makecell[l]{\textbf{Passive Rydberg Sensor}}
			& \makecell[l]{\textbf{Agentic Rydberg Receiver (Proposed)}} \\
			
			\midrule
			\midrule
			
			\makecell[l]{Primary\\ Objective}
			&
			\makecell[l]{\ac{RF} waveform demodulation via\\ electronic front end and \ac{DSP} chains}
			&
			\makecell[l]{\ac{RF} field detection via optical\\ readout of Rydberg atomic response}
			&
			\makecell[l]{Autonomous, calibration-aware \ac{RF} reception\\ and sensing across diverse wireless objectives} \\
			
			\midrule
			
			\makecell[l]{Control\\ Method}
			&
			\makecell[l]{Adaptive \ac{DSP}, feedback control,\\ and task-specific learned policies}
			&
			\makecell[l]{Manual laser tuning and offline\\ calibration with limited feedback}
			&
			\makecell[l]{Closed-loop perception, memory, Rydberg-\\reservoir reasoning, action, and feedback} \\
			
			\midrule
			
			\makecell[l]{Adaptation\\ Scope}
			&
			\makecell[l]{Digital and analog adaptation, including\\ gain, synchronization, and calibration}
			&
			\makecell[l]{Limited optical or atomic tuning,\\ often outside the communication loop}
			&
			\makecell[l]{Joint adaptation across \acs{RF}, optical, atomic,\\ calibration, and network-facing receiver functions} \\
			
			\midrule
			
			\makecell[l]{Response to\\ Degradation}
			&
			\makecell[l]{Channel, interference, noise, or hardware\\ diagnosis, depending on controller design}
			&
			\makecell[l]{Sensitivity or calibration-validity loss\\ without autonomous diagnosis}
			&
			\makecell[l]{Channel-induced degradation versus receiver-side\\ drift, with state-dependent recovery actions} \\
			
			\midrule
			
			Calibration
			&
			\makecell[l]{Pilot-based estimation and hardware\\ calibration, depending on architecture}
			&
			\makecell[l]{Offline or periodic atomic calibration\\ with limited online drift awareness}
			&
			\makecell[l]{Rydberg-reservoir selection among continued\\ reception, pilot update, and full recalibration} \\
			
			\midrule
			
			\multirow{15}{*}[0em]{\makecell[l]{Design\\ Principle\\ \textbf{(Proposed)}}}
			&
			\multicolumn{3}{l}{
				\makecell[l]{
					\textbf{Rydberg-Native Autonomy:} Atomic transition selection, laser detuning, optical readout, and \ac{RF} field estimation follow known quantum\\ and optical relationships. The controller extends this principle by using neutral-atom Hamiltonian dynamics as the decision substrate for\\ receiver management. It uses explicit action limits for physically valid control; reduced data requirements are outside the evaluated scope.
				}
			}\\
			
			\cmidrule{2-4}
			
			&
			\multicolumn{3}{l}{
				\makecell[l]{
					\textbf{Receiver-State Awareness:} As in classical hardware-aware control, the controller needs to separate receiver drift from external \ac{RF}\\ variation. For an \ac{RAR}, receiver-state separation requires optical and atomic observables to assess the validity of its operating point.
				}
			}\\
			
			\cmidrule{2-4}
			
			&
			\multicolumn{3}{l}{
				\makecell[l]{
					\textbf{Goal-Directed Adaptation:} The best action depends on the operational priority: calibrated field measurement, reliable waveform\\ reception, spectrum monitoring, interference localization, low calibration overhead, or receiver availability.
				}
			}\\
			
			\cmidrule{2-4}
			
			&
			\multicolumn{3}{l}{
				\makecell[l]{
					\textbf{Constrained Exploration:} Learning remains confined to safe hardware and operational boundaries, with fallback to conservative modes\\ when uncertainty is high or measurements fall outside validated regions. In the \ac{RRA}, this constraint is enforced through bounded\\ receiver-management actions rather than unrestricted control of sensitive hardware parameters.
				}
			}\\
			
			\cmidrule{2-4}
			
			&
			\multicolumn{3}{l}{
				\makecell[l]{
					\textbf{Human-Supervisable and Privacy-Preserving Decisions:} Early deployments require engineers to understand why the controller\\ recalibrated,
					changed an operating point, or declared degradation. Traceable logs, confidence estimates, and interpretable summaries are\\ therefore integral to the architecture.
					The \ac{RRA} supports this goal by linking its actions to receiver symptoms. For supervisory \ac{LLM}\\ functions, raw I/Q traces, calibration records, context metadata, and health logs should remain local, on edge or on-premise systems,\\ while external application programming interfaces (APIs) receive only sanitized
					summaries and remain advisory due to latency, cost,\\ context limits, nondeterminism, and validation needs.\\
				}
			}\\
			
			\midrule
			
			\multirow{10}{*}[0em]{\makecell[l]{Open\\Challenge}}
			&
			\multicolumn{3}{l}{
				\makecell[l]{
					\textbf{Multi-Time-Scale and Safe Receiver Control:} Wireless reception, \ac{RAR} stabilization, and calibration operate on different
					time scales.\\ Synchronization, filtering, demodulation, and field estimation require low latency, whereas supervisory laser retuning,
					atomic-state\\ selection, drift diagnosis, and calibration can evolve over seconds, minutes, or longer. Agentic control therefore requires
					a layered\\ structure: fast loops handle optical readout and signal processing; intermediate loops manage drift detection and calibration
					scheduling;\\ and slow loops support policy refinement, log analysis, \ac{DT} updates, and network coordination. Safety requires integration
					into this\\ layered stack since an agentic \ac{RAR} manages laser detuning, optical power, temperature, readout settings, atomic transitions,
					and\\ calibration modes, affecting hardware safety, receiver availability, and measurement validity. Its action space requires
					bounds on laser\\ power, detuning range, temperature, calibration duration, and acceptable service interruption. The controller should
					stay within validated\\ regions, fall back to conservative modes under high uncertainty, and report evidence, cost, and confidence.
				}
			}\\
			
			\cmidrule{2-4}
			
			&
			\multicolumn{3}{l}{
				\makecell[l]{
					\textbf{Digital Twins, Data Scarcity, and Sim-to-Real Transfer:}
					\ac{RAR} datasets are limited since experiments are hardware-specific, time-\\consuming, and sensitive to optical alignment, vapor-cell properties, laser stability, and environmental conditions. Data from one platform\\ rarely transfer directly to another, limiting purely data-driven learning and motivating physics-informed \acp{DT}.
					A practical
					\ac{RAR} \ac{DT} is\\ expected to represent the receiver response to \ac{RF} signals, laser settings, atomic transition choices, temperature variation,
					optical noise,\\ calibration actions, and wireless-channel dynamics. Such a twin supports policy training, stress testing, fault injection,
					and safe\\ exploration before deployment. Nevertheless, no \ac{DT} perfectly matches a real \ac{RAR}. Methods for addressing sim-to-real transfer include\\
					domain randomization over optical/\ac{RF} parameters, Bayesian calibration of twin parameters, transfer or
					few-shot fine-tuning on hardware\\ traces, online and meta-learning adaptation, hardware-in-the-loop validation, and physics-informed
					residual models that combine\\ atomic physics with experimental correction terms.
				}
			}\\
			
			\midrule
			
			\multirow{10}{*}[0em]{\makecell[l]{Research\\ Direction}}
			&
			\multicolumn{3}{l}{
				\makecell[l]{
					\textbf{Benchmarking, Reproducibility, and Standardization:}
					Agentic \ac{RAR} research needs common benchmarks. Without shared tasks and\\ metrics, it remains difficult to compare control strategies or measure progress across laboratories. Useful tasks include drift detection,\\ calibration scheduling, field-estimation recovery, atomic-transition selection, interference diagnosis, and spectrum monitoring. Each task\\ should define available observations, allowed actions, hardware constraints, and evaluation metrics.
					Evaluation needs to extend beyond\\ demodulation accuracy or sensing sensitivity. Important metrics include calibration error, recovery time, receiver availability, false\\ drift-alarm rate, interruption duration, action cost, confidence calibration, and robustness to unseen conditions. For network-assisted\\ \acp{RAR}, relevant metrics also include spectrum-awareness gain, interference-localization accuracy, and improvement in network-level\\ decision making.
					Reproducibility is equally important. \ac{RAR} communication experiments require reporting of \ac{RF} frequency, modulation\\ type, bandwidth, received field strength, optical parameters, calibration method, environmental conditions, and uncertainty estimates.
				}
			}\\
			
			\cmidrule{2-4}
			
			&
			\multicolumn{3}{l}{
				\makecell[l]{
					\textbf{Hybrid Integration and Deployment Roadmap:}
					Near-term \acp{RAR} are more likely to complement than replace classical receivers.\\ A classical \ac{RF} chain delivers high-throughput communication and low-latency synchronization, while an \ac{RAR} provides calibrated field\\ measurements, spectrum awareness, and specialized sensing. The agentic controller decides when to rely on each front end based on\\ reliability, latency, calibration confidence, and operational objectives.
					A realistic roadmap begins with bounded autonomy. Drift-aware\\ calibration provides a natural first step since it improves receiver stability and remains testable in controlled laboratory settings.\\ Subsequent demonstrations involve integrating \acp{RAR} with classical receivers, network-side reference signals, and edge \acp{DT}. Longer-term\\ systems extend toward multi-band monitoring, interference diagnosis, and coordinated sensing with multiple \acp{RAR}. Achieving these goals\\ requires collaboration among atomic physics, wireless communications, control theory, machine learning, and \ac{RF} hardware communities.
				}
			}\\
			
			\bottomrule
		\end{tabular*}
	\end{table*}

	\begin{figure*}[!t]
		\centering
		\includegraphics[width=0.94\textwidth]{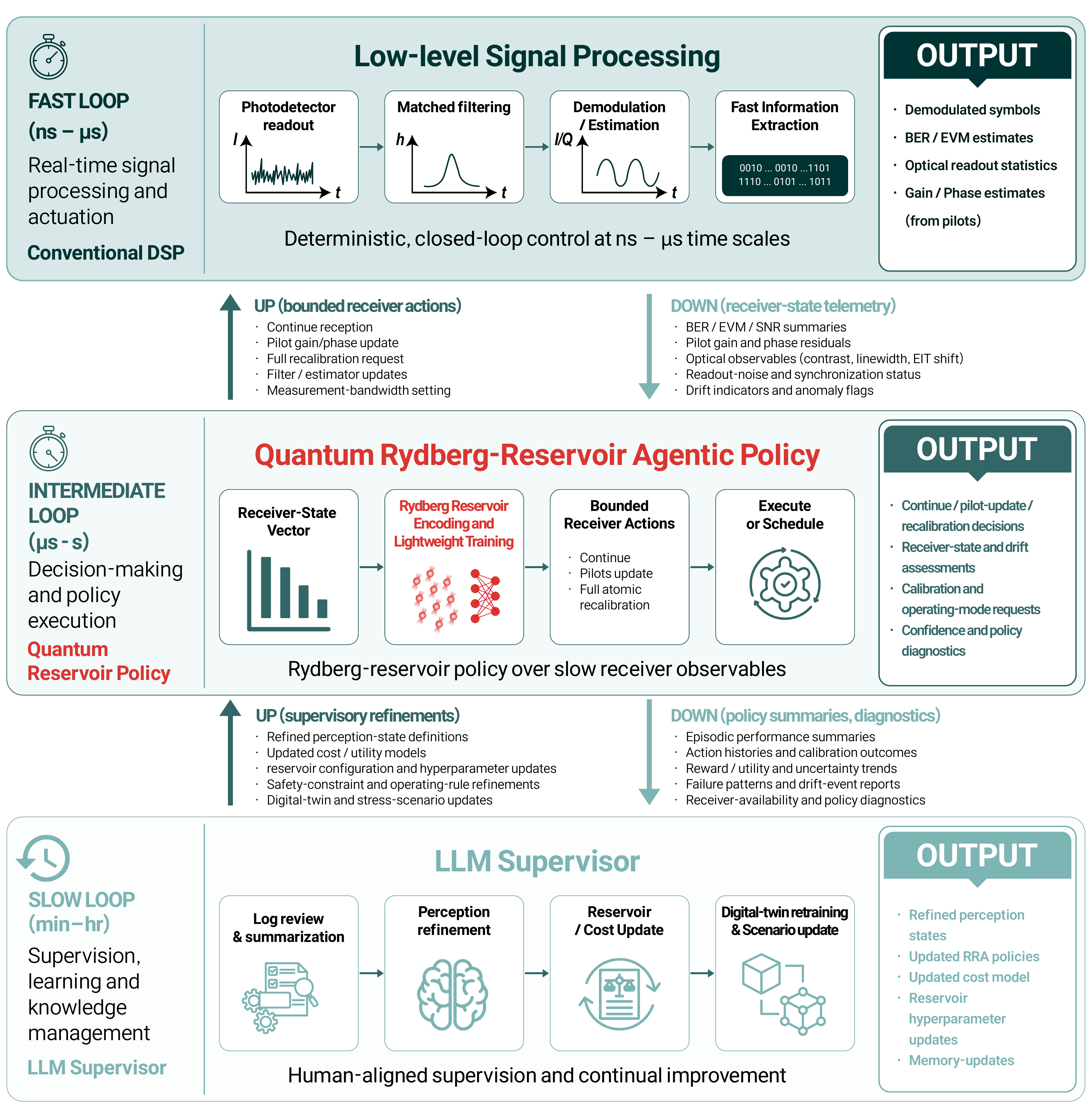}
		\caption{
		Multi-time-scale control architecture for an agentic \ac{RAR}. Fast loops execute low-latency optical readout, signal processing, field estimation, and demodulation. Intermediate loops manage drift detection, calibration scheduling, operating-point adjustment, receiver-health monitoring, and Rydberg-reservoir action selection. Slow supervisory loops orchestrate diagnostic reasoning, \ac{DT} updates, policy refinement, experiment planning, and human-in-the-loop or network-level coordination. The annotated intervals describe architectural scheduling levels, not measured inference times. A feasible decision interval depends on the complete sensing, computation, communication, and actuation budget.
		}
		\label{fig:S3}
	\end{figure*}
	
	\begin{table*}[t!]
		\centering
		\caption{
			Impairment settings and evaluation setup for the \ac{RAR} calibration case study
		}
		\label{tab:S2}
		
\begin{tabular}{lllll}
			\toprule
			
			\textbf{Type}
			& \textbf{Impairment}
			& \makecell[l]{\textbf{Parameter Setting}}
			& \makecell[l]{\textbf{Dominant Signature}}
			& \makecell[l]{\textbf{Agent Action}} \\
			
			\midrule
			\midrule
			
			\makecell[l]{Nominal}
			&
			\makecell[l]{No\\ impairment}
			&
			\makecell[l]{\acs{RF}-channel \acs{SNR} 35\,dB;\\ readout \acs{SNR} 32\,dB}
			&
			\makecell[l]{Stable probe observables/\\constellation, low \acs{BER}/\acs{EVM}}
			&
			\makecell[l]{Continue nominal operation} \\
			
			\midrule
			
			\multirow{8}{*}[0em]{Receiver}
			
			&
			\makecell[l]{Probe\\ detuning}
			&
			\makecell[l]{Normalized detuning\\ offset up to 0.12 \\(see Table~\ref{tab:S3})}
			&
			\makecell[l]{Probe-level shift, constellation\\ distortion, increasing \acs{EVM}}
			&
			\makecell[l]{Pilot update for mild drift;\\ full recalibration if persistent} \\
			
			\cmidrule{2-5}
			
			&
			\makecell[l]{Transit\\ broadening}
			&
			\makecell[l]{Transit-linewidth\\ scale 1.12}
			&
			\makecell[l]{Probe-contrast loss, reduced\\ separability, increasing \acs{BER}/\acs{EVM}}
			&
			\makecell[l]{Full recalibration} \\
			
			\cmidrule{2-5}
			
			&
			\makecell[l]{\acs{RF}-\acs{LO}\\ amplitude drift}
			&
			\makecell[l]{\acs{RF}-\acs{LO} scale\\ 0.88--0.92}
			&
			\makecell[l]{Gain-like constellation distortion,\\ pilot-gain magnitude shift}
			&
			\makecell[l]{Pilot update;\\ full recalibration if severe} \\
			
			\cmidrule{2-5}
			
			&
			\makecell[l]{Optical/readout\\ noise increase}
			&
			\makecell[l]{Readout \acs{SNR}\\ 20\,dB}
			&
			\makecell[l]{Cluster spread growth, increasing\\ \acs{BER}/\acs{EVM}, mostly valid reference}
			&
			\makecell[l]{Continue or apply pilot correction;\\  avoid full recalibration} \\
			
			\midrule
			
			\multirow{6}{*}[0em]{Channel}
			
			&
			\makecell[l]{Channel\\ phase drift}
			&
			\makecell[l]{Phase drift up to\\ 0.2\,rad}
			&
			\makecell[l]{Pilot-phase rotation, constellation\\ rotation, stable probe observables}
			&
			\makecell[l]{Pilot update} \\
			
			\cmidrule{2-5}
			
			&
			\makecell[l]{\acs{RF} \acs{SNR}\\ degradation}
			&
			\makecell[l]{\acs{RF}-channel \acs{SNR}\\ 20\,dB}
			&
			\makecell[l]{Increasing \acs{BER}/\acs{EVM} with\\ receiver observables largely stable}
			&
			\makecell[l]{Continue;\\ channel-side impairment} \\
			
			\cmidrule{2-5}
			
			&
			\makecell[l]{Rayleigh\\ fading}
			&
			\makecell[l]{Block-varying complex\\ Gaussian $\mathcal{CN}\lrA{0,1}$}
			&
			\makecell[l]{Block-wise gain, phase variation\\ with \acs{BER}/\acs{EVM} bursts}
			&
			\makecell[l]{Pilot update or continue} \\
			
			\midrule
			
			Mixed
			&
			\makecell[l]{Mixed\\ hard episode}
			&
			\makecell[l]{Phase drift up to 0.3\,rad;\\ \acs{RF}-channel \acs{SNR} \(20\,\mathrm{dB}\);\\ detuning offset up to 0.2;\\ transit scale 1.35;\\ \acs{RF}-\acs{LO} scale 0.75\\ (see Table~\ref{tab:S3})}
			&
			\makecell[l]{Sequential channel-side and\\ receiver-side impairments}
			&
			\makecell[l]{State-dependent action selection} \\
			
			\midrule
			\midrule
			
			\makecell[l]{Scenario/\\Motivation}
			&
			\multicolumn{4}{l}{
				\makecell[l]{
					A 16-\ac{QAM} uplink received by an \ac{RAR} is considered under time-varying channel and receiver impairments.\\ The case study highlights that \ac{RAR} operation is not only a demodulation problem, but also a receiver-management\\ problem: observationally similar \ac{BER} or \ac{EVM} degradation patterns arise from channel phase drift, \ac{RF} noise, fading,\\ probe detuning, transit broadening, \ac{RF}-\ac{LO} drift, optical readout noise, or stale calibration. These causes require\\ different responses: channel-like gain or phase distortion is typically corrected with a pilot update, receiver drift often\\ requires recalibration, and pure noise events rarely benefit from recalibration.
					At each control interval, the agent\\ chooses among three bounded actions: \texttt{continue}, \texttt{pilot\_update}, and \texttt{full\_recalibration}.\\
					Thus, the case study instantiates the agentic \ac{AI} architecture in Section~\ref{sec:3} of the main article as a receiver-state-aware\\ calibration problem in which the agent observes communication quality and receiver health, uses recent history, selects\\ a receiver-management action, and evaluates the resulting \ac{BER}, \ac{EVM}, and overhead.
				}
			}\\
			
			\midrule
			
			\makecell[l]{Simulation\\ Setup}
			&
			\multicolumn{4}{l}{
				\makecell[l]{
					The numerical evaluation is carried out using a Python-based time-domain 16-\ac{QAM} uplink simulator. The \ac{RAR} front\\ end is modeled as a four-level ladder atomic system and solved with RydIQule for each data, pilot, and calibration\\ symbol, as described in Section~\ref{sec:4:B} of the main article. The received optical response is corrupted by optical readout\\ noise, matched-filtered, and decoded using nearest-neighbor detection with respect to the active calibrated atomic\\ reference constellation.
                    The \ac{RRA} uses a custom Hamiltonian time-evolution solver; its bounded action output is coupled\\ to the \ac{RAR} simulation. Section~\ref{sec:4:C} of the main article describes the reservoir controller. The \ac{LLM} supervisor uses\\ GPT-5.5 Thinking with task-specific instructions for offline log inspection, failure-case analysis, and candidate\\ refinements. It is outside real-time actuation and \ac{BER}/\ac{EVM} computation, and its separate contribution is not quantified.\\ Table~\ref{tab:S3} summarizes the evaluated controller configuration and the scope of the comparative analysis.
				}
			}\\
			
			\bottomrule
		\end{tabular}
	\end{table*}

\section{Controller Specification, Training, and Timing}
\label{sec:controller-scope}
The case study evaluates a simulated local calibration controller. Its memory comprises calibration references, pilot correction, recent quality windows, action history, and post-action feedback. Rich episodic retrieval and network-assisted operation remain architectural extensions. The LLM is an offline advisory layer: logs and failure cases inform candidate refinements that undergo offline evaluation before incorporation into a policy update. No separate LLM benefit is inferred from the reported BER, EVM, or overhead.
Sections~\ref{sec:receiver-state}--\ref{sec:latency} document the evaluated RRA implementation, including normalization, sampling, pair selection, training, and analytical resource requirements. The reported evaluation uses twenty independent runs per scenario and technique, each stopped at one hundred observed bit errors; it does not use a fixed payload-bit or symbol horizon.

\begin{table*}[!t]
\centering
\caption{Case-study configuration and evaluation scope}
\label{tab:S3}

\begin{tabular}{@{}l>{\raggedright\arraybackslash}m{0.3\textwidth}>{\raggedright\arraybackslash}m{0.39\textwidth}@{}}

\toprule
\textbf{Component} & \textbf{Case-Study Specification} & \textbf{Implementation and Scope} \\
\midrule
\midrule
Receiver & Four-level RAR; 16-QAM; per-symbol time-domain response; RF and optical noise; 16-symbol recalibration & The four-level forward model excludes Doppler averaging, magnetic-sublevel structure, and finite laser linewidth; the reported comparisons are conditional on this model. \\
\midrule
State and controller & Eleven inputs; eighteen atoms; six readout times; $\M{Z}/\M{Z}\M{Z}$ observables; 653 coordinates; three actions & Normalization, encoding, initialization, feature indices, training, and decision settings are specified in Sections~\ref{sec:receiver-state}--\ref{sec:trace-evaluation}. \\
\midrule
Scenario settings & Nine impairment categories and settings in Table~\ref{tab:S2} & Detuning is normalized by the nominal excited-state linewidth; Section~\ref{sec:trace-evaluation} specifies impairment ramps, timing, and noise generation. \\
\midrule
Classical comparator & 107 reset tanh units; six updates; fixed random bias; 653 features and 1,962 fitted parameters & The same telemetry and three actions are used; equal feature and readout budgets do not imply equal computation. \\
\midrule
Evaluation & Six policies; nine scenarios; 20 independent runs per scenario and policy, stopping at 100 observed bit errors & Means and 95\% confidence intervals are reported. Scenario means receive equal weight; periodic overhead denotes a nominal cycle fraction. \\
\bottomrule
\end{tabular}
\end{table*}

The evaluated controller maps eleven receiver observables through an eighteen-atom reservoir to three action costs. The configuration below is used with the four-level RAR forward model.

\subsection{Receiver State}
\label{sec:receiver-state}
Decisions follow nonoverlapping windows of $W=50$ payload symbols. The ordered inputs are BER, EVM, optical-mean shift, optical-span shift, optical variance, pilot-gain magnitude and phase, BER and EVM changes, calibration age, and reference separability. Optical shifts are relative to startup calibration; span is the 95th minus 5th percentile, and variance is the sample variance. The retained pilot correction is $g$. Age counts absolute symbol slots since full calibration; separability is the minimum reference-constellation distance divided by its root-mean-square magnitude. Changes use the preceding window and are initially zero. In the digital twin, BER compares decoded and transmitted bits; EVM is the root-mean-square error between corrected matched-filter outputs $y_n/g$ at payload-symbol index $n$ and the active references for the transmitted symbols, normalized by the root-mean-square reference magnitude. Deployment requires corresponding reference data or validated estimates.

These inputs combine communication quality, optical health, correction state, and temporal context. Training traces alone determine each coordinate's mean and standard deviation, with equal total weight per trace. Standardized inputs are clipped to $\lrB{-3,3}$ and divided by three; standard deviations below $10^{-12}$ give zero. These statistics are frozen for validation and test. At $W=50$, window BER has resolution $1/200$; smaller BER values require aggregated errors and bit counts.

\subsection{Reservoir}
For atoms indexed by $i=1,\ldots,18$, an open chain with spacing $a$ has positions $r_i=\lrA{i-1}a$, uniform real angular Rabi frequency $\Omega_0$, and zero drive phase and detuning bias. The van der Waals coefficient $C_6$ satisfies $C_6/\lrA{\hbar\Omega_0a^6}=1$, where $\hbar$ is the reduced Planck constant. The local Pauli operators are $\M{X}_i$ and $\M{Z}_i$, and $\M{n}_i=\lrA{1-\M{Z}_i}/2$ is the excitation projector. For physical time $t$, normalized time $\tau=\Omega_0t$, and dimensionless local detunings $\tilde\Delta_i$, the Hamiltonian $\M{H}$ has the dimensionless form
\begin{align}
\tilde{\M{H}}&=\frac{\M{H}}{\hbar\Omega_0} %
=\frac12\sum_{i=1}^{18}\M{X}_i-\sum_i\tilde\Delta_i \M{n}_i
+\sum_{i<j}\frac{\M{n}_i \M{n}_j}{|i-j|^6}.
\end{align}
For normalized input coordinates $\tilde x_\ell$, $\ell=1,\ldots,11$, fixed coefficients $G_{i\ell}$ and their row-normalized values $\tilde G_{i\ell}$ determine the detunings through
\begin{align}
G_{i\ell}&=\sqrt{2/18}\cos\lrA{\pi\lrA{i-1/2}\ell/18},\\
\tilde{G}_{i\ell}&=\frac{G_{i\ell}}{\sum_{u=1}^{11}|G_{iu}|},\\
\tilde\Delta_i&=\sum_\ell \tilde{G}_{i\ell}\tilde x_\ell.
\end{align}
This full-column-rank map retains all input directions and bounds detuning by unity. Each decision resets the reservoir to the all-zero product state $\ket{0}{\!}^{\otimes18}$, holds the input fixed, and samples ideal unitary evolution at $\tau_m=m/2$, $m=1,\ldots,6$. Decoherence and finite-shot noise are excluded; inter-window memory resides in the classical state.

Complex128 matrix-free Lanczos propagation compares Krylov dimensions 32 and 64 with maximum step $0.5$. For a dimensionless propagation step $\delta\tau$, a difference between the state vectors obtained with Krylov dimensions 32 and 64 with Euclidean norm above $10^{-10}\delta\tau/3$ halves the step. The convergence check confirms a maximum absolute change below $10^{-8}$ across all retained observables at all six times when the maximum step and tolerance are tightened to $0.25$ and $10^{-12}\delta\tau/3$.
The feature vector concatenates the eleven normalized inputs and, at each of six times, eighteen $\M{Z}$ expectations and 89 raw $\M{Z}\M{Z}$ moments. Pairs are ordered by separation, then by site index: all 87 pairs within six sites, followed by $\lrA{1,8}$ and $\lrA{2,9}$. Thus $11+6\lrA{18+89}=653$ is the classical feature dimension; the Hilbert-space dimension is $2^{18}$. Direct inputs retain telemetry, while temporal moments add nonlinear features and distance-first ordering prioritizes stronger interactions. Eighteen atoms permit a 4-MiB complex128 state; the atom count, six readout times, and pair budget are design choices, not established optima.

\subsection{Actions and Fitting}
\label{sec:actions-fitting}
For actions $a$ ordered as continue, pilot update, and full recalibration, the control-symbol costs are $c_a=0,4,16$. Four corner pilots replace the gain by $g=\sum_s v_s^*y_s/\sum_s|v_s|^2$, using active references $v_s$ and matched-filter outputs $y_s$ for pilot index $s$, with the superscript $*$ denoting complex conjugation. Full recalibration transmits all sixteen symbols, replaces the reference constellation, and resets $g=1$ and age to zero. Nonfinite gain estimates or $|g|<10^{-6}$ retain the previous gain and incur their transmitted-symbol cost.

Three cloned receiver states evaluate each action followed by $W$ payload symbols, yielding action-cost targets $\kappa_a$:
\begin{align}
\kappa_a=\frac{\mathsf{BER}_a}{10^{-3}}+
\lrA{\frac{\mathsf{EVM}_a}{0.03}}^2+\frac{c_a}{W+c_a}.
\end{align}
where $\mathsf{BER}_a$  and $\mathsf{EVM}_a$ are fractions. A single affine output layer predicts $\hat{\M{\kappa}}=\B{A}\!^\top\B{z}+\B{b}$, where $\B{z}\in\R^{653}$ is the feature vector, $\B{A}\in\R^{653\times3}$ is the readout matrix, and $\B{b},\hat{\M{\kappa}} \in\R^3$ are the bias and predicted action-cost vectors, where the superscript $\top$ denotes transpose. For training-example index $n$, the target vector $\M{\kappa}_n$ contains the three action costs and $w_n$ is the sample weight. With ridge parameter $\lambda$, the fit minimizes
\begin{align}
\sum_n w_n\|\B{A}\!^\top\B{z}_n+\B{b}-\M{\kappa}_n\|_2^2
+\lambda\|\B{A}\|_{\mathrm F}^2,
\end{align}
where $\|\cdot\|_2$ and $\|\cdot\|_{\mathrm F}$ denote the Euclidean and Frobenius norms, respectively. Weights sum to one and give each training trace equal mass. The float64 singular value decomposition fit leaves the intercept unpenalized; $\lambda\in\lrC{10^{-6},10^{-4},10^{-2},1}$ is selected on validation traces. There are no hidden layers or gradient-training hyperparameters. The admissible action with minimum predicted cost is selected; ties within $10^{-12}$ favor lower control cost. The LLM does not issue per-window commands.

\subsection{Trace Generation, Training, and Evaluation}
\label{sec:trace-evaluation}
\textls[-1]{Evaluation uses twenty independent runs for each of the nine scenarios and six techniques. Every run terminates at one hundred observed payload-bit errors; the number of evaluated bits and symbols varies. The training partition uses seventy independent traces and validation uses fifteen, both disjoint from the evaluation runs. Separate PCG64 streams generate uniform 16-QAM payloads, RF noise, optical noise, fading, impairment timing, and behavior actions. Windows and counterfactual action branches remain in their parent trace's partition.}

\textls[-1]{Table~\ref{tab:S2} supplies impairment endpoints. Nonfading impairments ramp from nominal over 1,000 slots, starting at a slot drawn uniformly from the integers in 1,000--2,000. SNR ramps are linear in dB; other parameters vary linearly. The RF-LO endpoint is uniform in $\lrB{0.88,0.92}$; detuning is normalized by the nominal excited-state linewidth. Independent unit-power complex Gaussian fading is held for 50 slots. In the mixed case, receiver-side ramps start 1000 slots after phase and RF-SNR ramps. Startup is nominal. Circular complex Gaussian RF noise is referenced to the transmitted power before fading; real Gaussian optical noise is referenced to the fixed nominal noiseless photodetector signal. Unlisted settings remain nominal.}

Each training trace begins with 50 payload symbols and then applies behavior actions chosen uniformly. All three label branches clone the same pre-action state and use immutable disturbances indexed by absolute slot; control transmissions advance time. Labels compare complete 50-payload-symbol windows. A failed branch or empty training trace invalidates that realization rather than selecting only surviving data. Validation minimizes the equal-trace mean of $\mathsf{BER}/10^{-3}+\lrA{\mathsf{EVM}/0.03}^2+N_{\mathrm{control}}/\lrA{N_{\mathrm{payload}}+N_{\mathrm{control}}}$, where $N_{\mathrm{control}}$ and $N_{\mathrm{payload}}$ count control and payload symbols; failed candidates are ineligible and ties select smaller $\lambda$. Preprocessing, reservoir settings, and readouts are frozen before evaluation, without refitting. BER and EVM use payload observations; calibration symbols do not count toward the one-hundred-error stopping threshold. Pilot updates use four control symbols and full recalibration uses sixteen. The numerical evaluation uses zero computational delay; Section~\ref{sec:latency} analyzes the separate deployment timing budget.

\subsection{Analytical Cost and Conditional Timing}
\label{sec:latency}
The affine readout contains $3\lrA{653+1}=1{,}962$ parameters: 15,696\,bytes in float64. One prediction uses 1,959 real multiplications and 1,959 additions, including bias addition, plus admissibility-mask and tie-breaking logic. This accounting quantifies the compact output stage, not the full controller. For Hilbert-space dimension $D=2^{18}=262{,}144$, a complex128 state vector occupies exactly 4\,MiB, while a dense complex128 Hamiltonian or density matrix would occupy 1\,TiB. Matrix-free evolution avoids this dense allocation; additional solver work vectors increase the total memory requirement.

For $N$ atoms, $M$ observation times, $P$ selected pairs, $d_0$ direct inputs, and $K$ actions, write $D=2^N$, $q=N+P$, and $d=d_0+Mq$. A direct matrix-free implementation with precomputed real diagonal energies uses $L$ Hamiltonian-vector products, computes probabilities once per observation time, and sums the diagonal observables. Including the affine readout, the count $F_{\mathrm{count}}$ of real multiplications and additions is
\begin{align}
F_{\mathrm{count}}=L\lrA{4N+2}D
+M\lrB{\lrA{q+3}D-q}+2Kd.
\end{align}
For $N=18$, $M=6$, $P=89$, $d_0=11$, and $K=3$, this expression gives $19{,}398{,}656L+173{,}018{,}316$ operations. Exponential-solver vector algebra, coefficient construction, telemetry processing, and control logic are additional. These implementation-specific counts are neither measured latency nor algorithmic lower bounds.

\textls[-1]{The post-window decision path includes telemetry transfer and processing, encoding, evolution, observable extraction, readout, guard checks, and dispatch. The preceding collection window is counted separately. If $t_{\mathrm{H},\max}$ bounds one Hamiltonian-vector product, $L_{\max}$ bounds their count, and $T_{\mathrm{other},\max}$ covers the remaining stages, a sufficient condition for the available decision time $T_{\mathrm{decision}}$ is
\begin{align}
L_{\max}t_{\mathrm{H},\max}+T_{\mathrm{other},\max}
\le T_{\mathrm{decision}}.
\end{align}
For pipelining over $W$ uninterrupted payload slots while retaining the current setting, $T_{\mathrm{decision}}=WT_{\mathrm{s}}$, where $T_{\mathrm{s}}$ is the symbol period. This deployment schedule introduces an action delay that is excluded from the zero-delay numerical evaluation. A deadline for completed actuation additionally includes $c_aT_{\mathrm{s}}$ and actuator-settling time on the left side. Wall-clock latency depends on processor, numerical implementation, communication interfaces, and deployment scheduling. These expressions characterize analytical timing conditions, without a measured platform latency or a demonstrated real-time guarantee.}

A physical reservoir requires preparation, evolution, and measurement. All selected $\M{Z}$ and $\M{Z}\M{Z}$ moments share a measurement basis; each shot contributes to all 107 estimates. For serial execution with $S_m$ independent shots at time $\tau_m$, the reservoir-stage time is
\begin{align}
T_{\mathrm{reservoir}}=
\sum_{m=1}^{M}S_m\lrA{T_{\mathrm{prep},m}
+\frac{\tau_m}{\Omega_0}+T_{\mathrm{meas},m}},
\end{align}
where $T_{\mathrm{prep},m}$ and $T_{\mathrm{meas},m}$ denote preparation and measurement times at observation index $m$, and $\Omega_0$ is the angular Rabi frequency; transfer and classical processing are additional. With six readout times $\tau_m=m/2$ and common shot count $S_m=S$, there are $6S$ preparations and readouts, and the evolution-time sum is $10.5S/\Omega_0$. Shot counts depend on required statistical precision; numerical solver tolerance does not specify hardware measurement precision. The reported 72.25\% saving concerns control symbols and establishes neither real-time operation nor quantum computational advantage.
\section{Scenario-Wise Performance and Comparative Evaluation}
\label{sec:scenario-analysis}

\textls[-5]{Table~\ref{tab:scenario-comparison} compares the RRA with a classical reservoir and fixed or reactive calibration policies across nine scenarios. Aggregate BER, EVM, and overhead are equal-weight arithmetic means of the scenario values, rather than metrics pooled across scenarios over transmitted bits or reference energy. Twenty independent error-stopped runs are used for each scenario and technique; the nine scenarios describe operating-condition dependence.}

\subsection{Comparative Results}

The RRA has lower reported BER, EVM, and overhead than the classical reservoir in all nine settings. Their equal-weight means are $1.1895\times10^{-5}$ versus $1.5881\times10^{-5}$ BER, 1.7000\% versus 1.8822\% EVM, and 6.7278\% versus 8.4933\% overhead: relative reductions of 25.10\%, 9.68\%, and 20.79\%. Against periodic-50, all three metrics improve in eight settings. Under transit broadening, BER is $6.74\times10^{-6}$ versus $5.82\times10^{-6}$, while EVM is 1.58\% versus 1.82\% and overhead is 15.30\% versus 24.24\%. Against BER-triggered control, mean BER and EVM decrease by 89.86\% and 43.35\%, but overhead increases by 24.71\%. These point comparisons do not establish statistical significance.
Across the nine settings, RRA BER has median $4.83\times10^{-6}$ and range $9.80\times10^{-8}$--$6.01\times10^{-5}$; EVM has median 1.59\% and range 1.40--2.29\%; overhead has median 5.40\% and range 0.50--17.20\%. These ranges describe impairment heterogeneity. Startup-only calibration has lower overhead than the RRA in all nine scenarios, but higher BER and EVM; its mean overhead is 0.0269\%.

The classical reservoir receives the same eleven telemetry inputs, explicit receiver history, and three actions as the RRA. Both expose 653 features to a three-output affine readout with 1,962 fitted parameters. This construction matches the feature and readout budgets, not expressive power or total computational cost. Both learned controllers admit pilot updates, avoiding the action-set difference present in comparisons against the fixed and BER-triggered schedules. Action proportions alone cannot predict performance after an action is removed, since later receiver states and decisions also change.
The case study examines the complete calibration policy within the proposed receiver-management architecture. A component-wise study of receiver-state features, reservoir size, pairwise observables, and the pilot-update action lies outside the present evaluation. The reported gains therefore do not establish the contribution of any individual component or the optimality of the selected reservoir configuration.

\begin{table}[!t]
\centering
\caption{Scenarios in which the RRA outperforms each reference}\label{tab:scenario-comparison}
\begin{tabular*}{0.9\linewidth}{@{\extracolsep{\fill}}lccc@{}}
\toprule
\textbf{Reference} & \textbf{BER} & \textbf{EVM} & \textbf{Overhead}\\
\midrule
\midrule
Startup-only        & 9 & 9 & 0\\
Periodic-100        & 9 & 9 & 7\\
Periodic-50         & 8 & 9 & 9\\
BER-triggered       & 9 & 9 & 5\\
Classical reservoir & 9 & 9 & 9\\
\midrule
\multicolumn{4}{@{}l@{}}{\rlap{\parbox[t]{0.9\linewidth}{\raggedright No ties occur; RRA BER is higher only under transit broadening against periodic-50. Counts refer to nine different scenarios, not independent repeated trials.}}}\\
\bottomrule
\end{tabular*}
\end{table}

\balance

\subsection{Classical Reservoir Comparator}
The classical reservoir has 107 tanh units, resets at each decision, and uses six updates indexed by $m$ with the input held constant:
\begin{align}
\B{h}^{(0)}&=\B{0},\\
\B{h}^{(m)}&=\lrA{1-\alpha}\B{h}^{(m-1)} \nonumber\\
&\quad+\alpha\tanh\,\lra{\B{V}\B{h}^{(m-1)}+\B{U}\tilde{\B{x}}
+\B{b}_{\mathrm{res}}},
\end{align}
where $\B{h}^{(m)},\B{b}_{\mathrm{res}}\in\R^{107}$ are the reservoir state and bias, $\tilde{\B{x}}\in\R^{11}$ is the normalized input, $\B{V}\in\R^{107\times107}$ and $\B{U}\in\R^{107\times11}$ are the recurrent and input matrices, and $\alpha$ is the leakage coefficient. Concatenating the eleven normalized inputs with the six 107-unit states gives 653 features. The recurrent matrix uses a Bernoulli connectivity mask with probability 0.10; the fixed reservoir bias is uniform on $\lrB{-0.1,0.1}$. Reservoir weights are fixed, and the three affine outputs predict the action costs defined in Section~\ref{sec:actions-fitting}. Only the readout is fitted by trace-weighted ridge regression, with an unpenalized intercept. No online learning occurs during validation or testing. The reset convention assigns inter-window history to the telemetry; this comparator is not a persistent-state echo state network.
A single classical-reservoir model is retained and frozen for all twenty evaluation runs per scenario. The reported uncertainty is conditional on the retained model.

\section{Evaluation Protocol and Confidence Intervals}
\label{sec:evaluation-ci}
The equal-weight mean overheads are 6.7278\% for the RRA and 24.2424\% for periodic-50, giving a 72.25\% relative reduction. Compared with 8.4933\% for the classical reservoir, the RRA reduction is 20.79\%. Periodic-100 and periodic-50 are plotted at their nominal cycle fractions, $100\lrA{16/116}=13.7931\%$ and $100\lrA{16/66}=24.2424\%$, with zero-width intervals. These deterministic references omit finite-run startup and terminal-cycle corrections. Computation, actuator settling, and hardware measurement time are separate costs.

Under the error-stopped evaluation, startup-only overhead varies with payload length and averages 0.0269\% across scenarios (95\% interval: 0.0263--0.0274\%). For $N_{\mathrm{payload}}$ transmitted payload symbols and sixteen startup symbols, its run overhead is $100\times16/\lrA{N_{\mathrm{payload}}+16}\%$. Adaptive overhead depends on the actual control counts, with four-symbol pilot updates and sixteen-symbol full recalibrations. Action proportions summarize decision frequency, whereas mean overhead is calculated from each run's control and payload counts. These summaries have different denominators; the displayed action percentages are not converted directly into mean overhead.

Per scenario and technique, BER is $\hat p=2000/\sum_{j=1}^{20}B_j$, where $B_j$ is the number of evaluated payload bits through the hundredth error in run $j$. Its nominal 95\% interval is $\lrB{0.9566\hat p, 1.0443\hat p}$, using the rare-error waiting-time approximation for 2,000 stopped errors. The multipliers are the 2.5th and 97.5th percentiles of a unit-scale gamma distribution with shape 2,000, divided by 2,000. This approximation assumes effectively independent bit errors at a common rate within a scenario and technique; burst errors or changing error rates can alter coverage.
EVM and adaptive or startup overhead are averaged over the twenty
runs. For run mean $\bar x$ and empirical run standard deviation
$\hat\sigma$, their scenario intervals are
$\bar x\pm2.0930 \hat\sigma/\sqrt{20}$. For scenario
estimates $\hat\mu_s$ and standard errors $u_s$, the aggregate
is $\hat\mu=\sum_{s=1}^{9} \hat\mu_s/9$ with interval
$\hat\mu\pm1.96\sqrt{\sum_{s=1}^{9}u_s^2}/9$, assuming
independent scenario estimates. BER uncertainty propagation uses
$u_s\simeq\hat p_s/\sqrt{2000}$. Equal weighting is across
scenario estimates, rather than pooling bits across all scenarios.
These intervals are marginal and approximate; they do not constitute
simultaneous coverage or a paired significance test. For the classical
comparator, they are conditional on the single retained model.

For the RRA, the aggregate 95\% intervals are
\[
\begin{aligned}
&\lrB{1.1579, 1.2211}\times10^{-5} &&\text{for BER},\\
&\lrB{1.6818, 1.7182}\%            &&\text{for EVM, and}\\
&\lrB{6.5485, 6.9070}\%            &&\text{for overhead}.
\end{aligned}
\]
Analytical resource counts and these performance intervals do not
establish measured latency or quantum computational advantage.
\end{document}